\RequirePackage[T1]{fontenc}
\newcommand{\CLASSINPUTbaselinestretch}{0.98}
\documentclass[conference,9pt,letterpaper]{IEEEtran}

\usepackage{amsmath,amssymb}
\usepackage{algorithm}
\usepackage[noend]{algorithmic}
\usepackage{graphicx}
\usepackage[dvipsnames]{xcolor}
\usepackage{url}
\usepackage{multirow}
\usepackage{tikz}
\usepackage{array}
\usepackage{booktabs}
\usepackage{colortbl}
\usepackage{wrapfig}
\usepackage{siunitx}
\usepackage{listings}
\usepackage{enumitem}
\usepackage[caption=false,font=footnotesize]{subfig}
\usepackage{cite}
\usepackage[hidelinks]{hyperref}
\usepackage{pifont}
\usepackage{enumitem}
\usepackage{balance}
\setlist[itemize]{leftmargin=*,nosep}
\setlist[enumerate]{leftmargin=*,nosep}

\definecolor{latteGreen}{HTML}{40A02B}
\definecolor{latteText}{HTML}{4C4F69}
\definecolor{latteBase}{HTML}{EFF1F5}

\newcommand{\circnum}[1]{\ding{\the\numexpr181+#1\relax}}

\lstdefinestyle{command}{
  basicstyle=\ttfamily\scriptsize,
  breaklines=true,
  breakatwhitespace=false,
  columns=fullflexible,
  keepspaces=true,
  frame=single
}

\newcommand{\editHL}[1]{#1}

\definecolor{latteGreen}{HTML}{40A02B}
\definecolor{latteText}{HTML}{4C4F69}
\definecolor{latteBase}{HTML}{EFF1F5}
\definecolor{latteBlue}{HTML}{1E66F5}
\definecolor{lattePeach}{HTML}{FE640B}
\definecolor{latteRed}{HTML}{DD7878}

\begin{document}

\emergencystretch=1em
\raggedbottom

\title{EvolveHLS: Evolving HLS Algorithms with LLMs \\ Across Design Families}

\makeatletter
\newcommand{\linebreakand}{%
  \end{@IEEEauthorhalign}\hfill\mbox{}\par
  \mbox{}\hfill\begin{@IEEEauthorhalign}}
\makeatother

\author{
\IEEEauthorblockN{Qihang Wu}
\IEEEauthorblockA{Arizona State University\\
Tempe, Arizona, USA\\
qihangwu@asu.edu}
\and
\IEEEauthorblockN{Atmadip Dey}
\IEEEauthorblockA{Arizona State University\\
Tempe, Arizona, USA\\
atmadipd@asu.edu}
\and
\IEEEauthorblockN{Nicolas Bohm Agostini}
\IEEEauthorblockA{Pacific Northwest National Lab\\
Richland, Washington, USA\\
nicolas.agostini@pnnl.gov}
\and
\IEEEauthorblockN{Ankur M Limaye}
\IEEEauthorblockA{Pacific Northwest National Lab\\
Richland, Washington, USA\\
ankur.limaye@pnnl.gov}
\linebreakand
\IEEEauthorblockN{Fabrizio Ferrandi}
\IEEEauthorblockA{Politecnico di Milano\\
Milan, Italy\\
fabrizio.ferrandi@polimi.it}
\and
\IEEEauthorblockN{Antonino Tumeo}
\IEEEauthorblockA{Pacific Northwest National Lab\\
Richland, Washington, USA\\
antonino.tumeo@pnnl.gov}
\and
\IEEEauthorblockN{Aman Arora}
\IEEEauthorblockA{Arizona State University\\
Tempe, Arizona, USA\\
aaror112@asu.edu}
\and
\IEEEauthorblockN{Vidya A. Chhabria}
\IEEEauthorblockA{Arizona State University\\
Tempe, Arizona, USA\\
vachhabr@asu.edu}
}
\IEEEoverridecommandlockouts
\IEEEaftertitletext{\vspace{-2\baselineskip}}

\maketitle

\begin{abstract}
A high-level synthesis (HLS) compiler performs allocation, scheduling, and binding with fixed, human-written heuristics. Hyperparameter tuning adjusts the exposed parameters of these heuristics for each design. However, the heuristic code stays one-size-fits-all and limits the achievable quality of results (QoR). This paper presents EvolveHLS, to our knowledge the first framework for repository-scale evolution of the heuristics of an HLS compiler. EvolveHLS uses an agentic flow with Monte Carlo Tree Search to evolve the heuristic code and tune hyperparameters of the open-source compiler PandA-Bambu, stage by stage. Each design then requires its own evolution, which incurs a large token and compute cost. EvolveHLS therefore introduces a methodology to transfer evolved algorithms across designs, with a one-time offline step to build design families. It evolves one design of each family and applies the evolved algorithm to all designs of the family. An unseen design is only classified into a family from a single run of the original compiler, with no tuning, no evolution, and no tokens. Across 30 PolyBench benchmarks, design-specific EvolveHLS reduces the mean weighted latency-area cost by
45.1\% compared to the original compiler, in 39.3~hours per design. At an equal runtime of 11.4~hours, the reduction is
10.8\% compared to OpenTuner hyperparameter tuning. On unseen designs, family-specific EvolveHLS reduces the mean cost by 29.9\% compared to the original
compiler, in 23.3~minutes per design. This is 101$\times$ faster than design-specific evolution and about 30$\times$ faster than OpenTuner. With the best of all four family representatives, it is about 12$\times$ faster than OpenTuner and has a lower mean cost.
\end{abstract}

\par\vspace{-4pt}
\section{Introduction}
\vspace{-2pt}
\label{sec:introduction}
\noindent\textbf{High-level synthesis.}
High-level synthesis (HLS) translates C/C++ programs into register transfer level (RTL) implementations.
An HLS compiler, such as PandA-Bambu~\cite{ferrandi2021bambu}, performs function allocation, module allocation,
scheduling, and binding in stages. These stages use fixed heuristics that trade parallel execution against resource sharing and therefore trade off latency and area of the RTL implementation. However, designs differ in their operation dependencies and requirements, and therefore the same heuristic does not fit all designs.

\noindent\textbf{Hyperparameter tuning.}
Hyperparameter tuning is an established method for adapting electronic design automation (EDA) tools, including HLS
compilers, to individual designs.
Algorithm configuration methods~\cite{hutter2009paramils,hutter2011smac} and OpenTuner~\cite{ansel2014opentuner}
search the parameter settings to improve design-specific quality of results (QoR) of various algorithms and EDA tools and flows~\cite{jung2021autotuner}.
However, tuning selects only among the fixed algorithms that the compiler already implements and therefore stays one-size-fits-all, limiting the achievable QoR.

\noindent\textbf{Code evolution for EDA tools.}
Inspired by AlphaEvolve~\cite{novikov2025alphaevolve}, recent work uses large language model (LLM) agents to build
design-adaptive EDA tools through code
evolution~\cite{wu2026physical,jafri2026grevolve,wu2026vprevolve,yu2026abcevolve}.
In code evolution, an agent edits the source code of an EDA tool, rebuilds the tool, and runs it on a design.
The measured QoR then guides the next edit.
While tuning changes only the parameters of a heuristic, code evolution can write an algorithm that the tool does not
yet contain.

\noindent\textbf{Code evolution for HLS.}
Prior evolution work for HLS has modified only the input application code or only the scheduling algorithm.
HLSPilot rewrites application C/C++ and tunes HLS directives~\cite{xiong2024hlspilot}.
HeuriGym~\cite{chen2026heurigym}, RKHS~\cite{ahir2026rkhs}, and AlphaEvolve-XLS~\cite{alphaevolvexls2026} each
generate or evolve a single scheduling heuristic.
To our knowledge, no prior work evolves HLS heuristics across stages at repository scale.

\noindent\textbf{EvolveHLS.}
We present EvolveHLS, a framework for repository-scale evolution of the heuristics in the open-source HLS compiler
PandA-Bambu. EvolveHLS uses an agentic flow built on Monte Carlo Tree Search (MCTS) for automatic heuristic design~\cite{zheng2025mctsahd}.
The flow evolves the function allocation, module allocation, scheduling, and binding code stage by stage, and it tunes
the hyperparameters of each stage together with the code. The result is a design-adaptive compiler with heuristics specialized to each design.

\begin{figure}[!t]
\centering
\includegraphics[width=0.66\columnwidth]{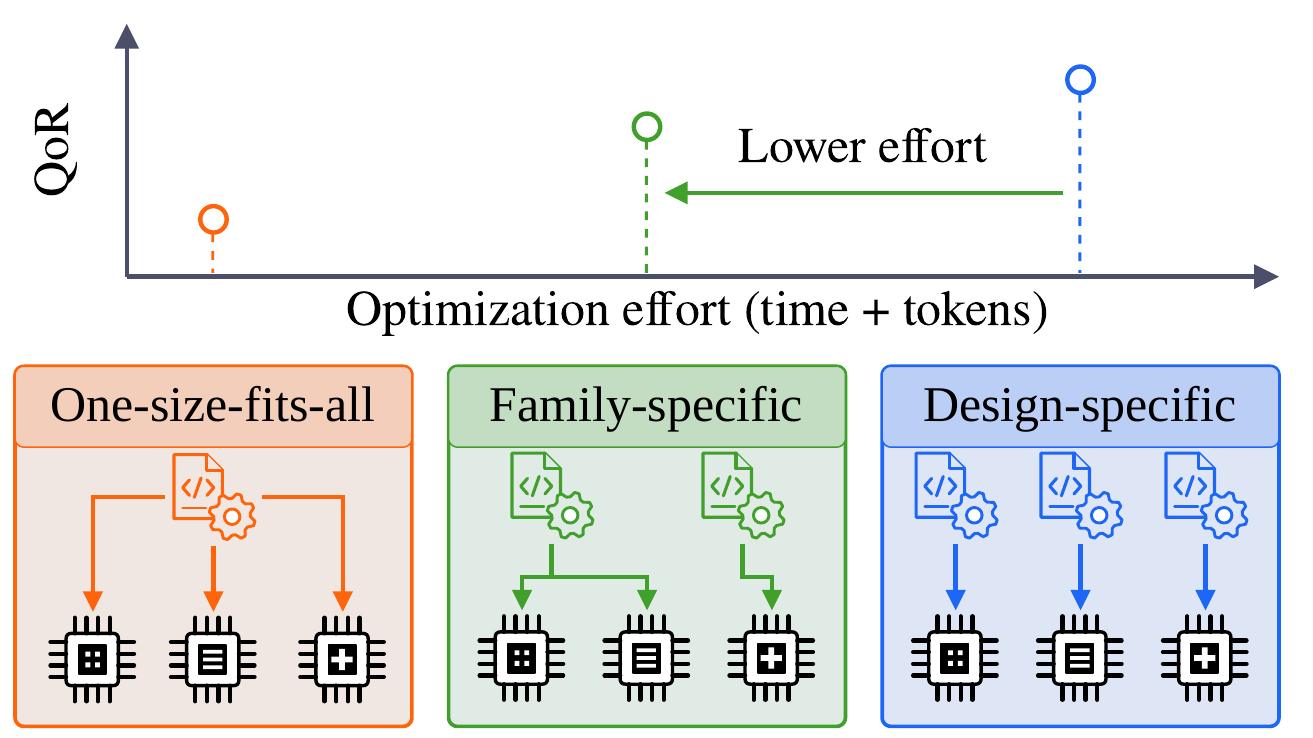}
\par\vspace{-6.5pt}
\caption{The one-size-fits-all tool, family-specific EvolveHLS, and design-specific EvolveHLS compared in QoR and
optimization \editHL{effort}.}
\label{fig:adaptation}
\end{figure}

Design-specific evolution carries a high \editHL{optimization effort in compute and tokens~\cite{wu2026vprevolve, jafri2026grevolve}.}
Each design requires its own optimization run with repeated LLM calls, compiler builds, and design evaluations.
EvolveHLS therefore evolves an algorithm once and transfers it to a group of designs, called a \emph{design family}.
A design family holds designs that respond similarly in a hyperparameter tuning experiment. Family-specific EvolveHLS needs no LLM calls and no additional tuning and shows which designs can share an evolved algorithm.
We call the application of evolved code and tuned hyperparameters to another design \emph{cross-design optimization transfer}.

An unseen design needs no tuning and no evolution, since EvolveHLS only classifies it into a design family that
already exists. The classification uses features of the C/C++ code of the design and of a single run of \emph{stock Bambu}, the
existing compiler with its original heuristics. These features include operation types and area.
EvolveHLS then applies the evolved code and tuned hyperparameters of that family's representative.
This paper thereby introduces \emph{family-specific EvolveHLS}, in which the designs of a family share one evolved tool.
We call evolution on each design itself \emph{design-specific EvolveHLS}.
Figure~\ref{fig:adaptation} compares three ways to match tools to designs.
The one-size-fits-all tool serves every design at no optimization \editHL{effort}, while design-specific EvolveHLS
evolves code for each design at the highest \editHL{effort}.
Family-specific EvolveHLS evolves code once per family. Compared to design-specific EvolveHLS, it gives
up some QoR for a much lower effort. We evaluate EvolveHLS on the PolyBench benchmark suite~\cite{pouchet2016polybench}.
\editHL{We measure QoR with a weighted latency-area cost, normalized to stock Bambu, and a lower cost means better
QoR.}
Our contributions are:
\begin{itemize}
\item \textbf{Code evolution for HLS.} To our knowledge, EvolveHLS is the first framework to perform repository-scale
evolution of the heuristics of an HLS compiler with an agentic flow that combines MCTS, stage-restricted code changes,
and tuning.
Design-specific EvolveHLS reduces mean cost by 45.1\% compared to stock Bambu, in 39.3~hours per design, and by
10.8\% compared to OpenTuner at an equal runtime of 11.4~hours.
\item \textbf{Family-guided optimization transfer.}
We propose a methodology to transfer evolved algorithms across designs, with a
one-time offline cost to build design families.
\editHL{On unseen designs, family-specific EvolveHLS needs no tuning and no LLM tokens.
With the family rule and one representative, it reduces the mean cost by 29.9\% compared to stock Bambu, to 0.701,
in 23.3~minutes, which is about 30$\times$ faster than OpenTuner.
With the best of all four representatives, it reaches a mean cost of 0.602 in 56.0~minutes, compared to 0.659 for
OpenTuner in 11.4~hours.}
\end{itemize}

\begin{figure*}[!htbp]
\centering
\includegraphics[width=\textwidth]{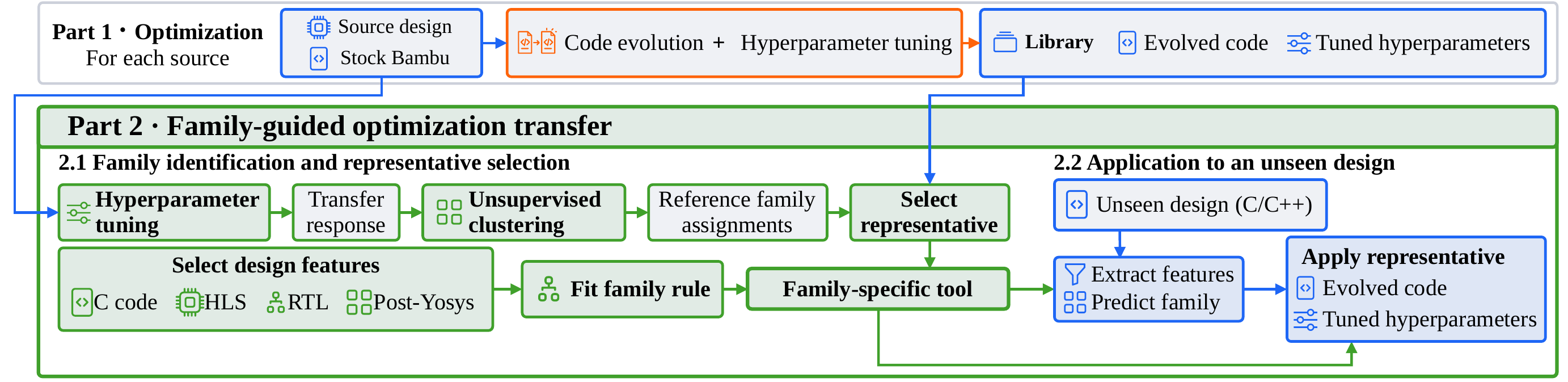}
\vspace{-6mm}
\caption{Overview of the EvolveHLS framework.}
\label{fig:framework}
\end{figure*}

\begin{figure*}[!t]
\centering
\includegraphics[width=\textwidth]{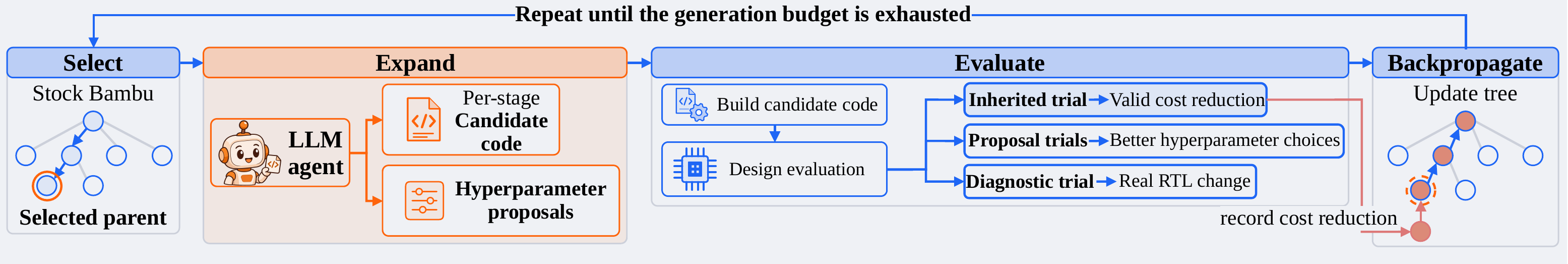}
\vspace{-15pt}
\caption{One generation of code evolution with hyperparameter tuning in EvolveHLS.}
\label{fig:workflow}
\end{figure*}

\begin{algorithm}[!t]
\caption{MCTS-based code evolution and hyperparameter tuning}
\label{alg:evolution}
\begin{algorithmic}[1]
\REQUIRE Original code $P_0$, design $d$, cost $C(P,\theta)$, budget $G$
\ENSURE Best accepted code $P$, tuned hyperparameters $\theta$
\STATE \label{line:init}Obtain $\theta$ by initial OpenTuner tuning on $P_0$.
\STATE \label{line:root}Set $P\gets P_0$ and root the tree at $P_0$.
\FOR{$g=1,\ldots,G$}
  \STATE \label{line:stage}Set the active stage $s(g)$.
  \STATE \label{line:select}\textbf{Select} the parent $P_{\mathrm{parent}}$ by UCT, Equation~\eqref{eq:uct}.
  \STATE \label{line:expand}\textbf{Expand} $P_{\mathrm{parent}}$ in stage $s(g)$ into $P'$ and propose $\Theta'$.
  \STATE \label{line:evaluate}\textbf{Evaluate} $P'$ with $\theta$ and with each member of $\Theta'$.
  \IF{the inherited trial is valid}\label{line:valid}
    \STATE \label{line:thetap}Set $\theta'$ to the lowest-cost valid choice in $\{\theta\}\cup\Theta'$ on $P'$.
    \IF{$C(P',\theta)<C(P,\theta)$}\label{line:codeif}
      \STATE \label{line:accept}Set $(P,\theta)\gets(P',\theta')$.
    \ELSIF{$\theta'\ne\theta$ and the retest gives $C(P,\theta')<C(P,\theta)$}\label{line:retest}
      \STATE \label{line:adopt}Set $\theta\gets\theta'$.
    \ENDIF
  \ENDIF
  \STATE \label{line:diag}Exclude $P'$ from expansion if its RTL matches the parent's.
  \STATE \label{line:backprop}\textbf{Backpropagate} the cost and visit count to the root.
\ENDFOR
\RETURN $(P,\theta)$\label{line:return}
\end{algorithmic}
\end{algorithm}
\par\vspace{-2pt}
\section{EvolveHLS: Code Optimization via MCTS}
\label{sec:evolution}
\label{sec:overview}
\label{sec:method}
\vspace{-2pt}
\noindent
EvolveHLS has two parts, as shown in Figure~\ref{fig:framework}.
Part~1 is the optimization, which runs once for each source design.
Its inputs are the source design, which is HLS-ready C/C++ code, and stock Bambu
(\textcolor{latteBlue}{blue}).
An agent evolves the compiler code and tunes its hyperparameters (\textcolor{lattePeach}{orange}),
guided by evaluation feedback on correctness and cost (QoR).
Each run adds its evolved code and tuned hyperparameters to a library
(\textcolor{latteBlue}{blue}), as this section describes.
Part~2 is family-guided optimization transfer, which Section~\ref{sec:transfer} describes.

Algorithm~\ref{alg:evolution} describes the code evolution for one source design.
The evolution starts from the \emph{original stock Bambu code}. 300 OpenTuner~\cite{ansel2014opentuner} trials on the original code provide the initial hyperparameters
(line~\ref{line:init}), since Bambu's defaults are not the best choice for every design.
Hyperparameter tuning and code evolution then proceed together, since code changes can introduce new hyperparameters
to tune. EvolveHLS builds on MCTS for algorithm heuristic design~\cite{zheng2025mctsahd}.
MCTS grows a tree of candidates and decides which candidate to develop next.
Each \emph{node} of the tree is a code revision, as shown in the left panel of Figure~\ref{fig:workflow}.
The \emph{root} is the original code, and a \emph{child} is a revision that the agent derives from its \emph{parent}
node. The tree keeps every revision, so a revision that does not lower the cost at first can still lead to a better one.  A \emph{controller} runs Algorithm~\ref{alg:evolution}.
It maintains the tree and calls the LLM agent, which edits the code, and the evaluator, which measures the cost.
Each iteration is a \emph{generation} with four steps, namely select, expand, evaluate, and
backpropagate (Figure~\ref{fig:workflow}).
The controller also maintains the \emph{best accepted} code $P$ and hyperparameters
$\theta$, which change when a candidate lowers cost.

\noindent\textbf{Select.}
The select step (line~\ref{line:select}) chooses the revision that the next edit starts
from and needs no LLM call.
Each node $n$ stores its \emph{best cost} $B(n)$ and its \emph{visit count} $N(n)$.
\editHL{For a node with children, $B(n)$ is the lowest best cost among its children and $N(n)$ is the sum of their
visit counts.}
The first four generations each create one draft from the original code.
From generation 5, for a child $c$ of node $n$, the controller computes the upper confidence bound for trees (UCT),
\begin{equation}
 \operatorname{UCT}(c)=\frac{C_{\max}-B(c)}{C_{\max}-C_{\min}}
 +\lambda_t\sqrt{\frac{\ln\bigl(N(n)+1\bigr)}{N(c)}}.
 \label{eq:uct}
\end{equation}
Here, $C_{\min}$ and $C_{\max}$ are the lowest and highest costs recorded in the tree.
The first term favors a child whose branch holds a low cost
(\emph{exploitation}), and the second
a child whose branch holds few revisions (\emph{exploration}).
The exploration weight $\lambda_t=\lambda_0(1-t/G)$ decreases with the number $t$ of completed generations.
Starting at the root, the controller follows the eligible child with the largest UCT value until it reaches a node to
expand.
\emph{Progressive widening} lets the controller stop at an internal node $n$ with $k(n)$ children and give it a new
child when $\lfloor N(n)^\beta\rfloor\geq k(n)$, where $0<\beta<1$.
\editHL{A selected leaf, which is a node without children, stays the parent for four consecutive generations and
receives one child in each, while a selected internal node or root receives one child.}

\noindent\textbf{Expand.}
In this step (line~\ref{line:expand}, \textcolor{lattePeach}{orange} panel), the LLM agent edits the selected
parent into a new revision, the candidate code
$P'$\editHL{, and proposes hyperparameter values $\Theta'$.}
Each generation edits one of four compiler stages (line~\ref{line:stage}): function allocation, module
allocation, scheduling, or binding.
For this \emph{active stage}, EvolveHLS defines the hyperparameters that the agent can
propose, and the source files that it can modify.
These are the C++ files in the directory of the active stage under \texttt{src/HLS/} of
Bambu, \editHL{which holds 72 such files across the four stages.}
Generations 1 to 4 edit the four stages in order, and each later group of four generations
starts one stage later. All stages share one tree.
We found that different designs are sensitive to different stages of HLS: some to
scheduling, others to function allocation.
Staging ensures that every run explores all four stages within the limited generation budget.
Section~\ref{sec:discussion} shows that staging lowers the cost.

A \emph{proposal operator} tells the agent which kind of edit to make.
The agent adds a new mechanism to the heuristic, changes thresholds, weights, or constants, reuses an idea from
another low-cost revision, or proposes the next change from the edits and costs along the path from the root to the
parent.
The four generations of a selected leaf apply the four operators in turn.
The rotation of the active stage therefore varies the stage that each operator edits.
A child that progressive widening adds reuses ideas from revisions in other branches.
The prompt also includes the changes already tried from the parent, the best accepted
hyperparameters, and prior tuning feedback.

\noindent\textbf{Evaluate.}
In the evaluate step (line~\ref{line:evaluate}, \textcolor{latteBlue}{blue} panel), EvolveHLS builds $P'$ and runs
several trials.
A \emph{trial} is one run of the evaluation flow with one code revision and one hyperparameter setting.
The evaluation flow generates the RTL with the compiler, checks it with C/RTL co-simulation, and synthesizes it with
Yosys for Nangate45.
It returns a validity flag and the weighted latency-area cost
\begin{equation}
 C(P,\theta)=w_{\mathrm{L}}\frac{L}{L_0}+w_{\mathrm{A}}\frac{A}{A_0},
 \label{eq:cost}
\end{equation}
where $L$ and $A$ are the latency and area of the generated hardware, and $L_0$ and $A_0$ are those of the original
code with default hyperparameters.
The weights sum to one, so the original code has a cost of one\editHL{, and a lower cost means better QoR.}
The \emph{inherited trial} runs $P'$ with the best accepted hyperparameters $\theta$, so a cost difference from $P$
comes from the code alone.
Each \emph{proposal trial} runs $P'$ with one member of $\Theta'$, so \editHL{their differences} come from the
hyperparameters.

The controller then decides on the code and the hyperparameters separately
(lines~\ref{line:valid} to~\ref{line:adopt}).
An invalid inherited trial rejects the candidate code and its proposed hyperparameters.
The retest of line~\ref{line:retest} runs $\theta'$ on the retained code, since hyperparameters
selected on rejected code may not improve the retained code.
An edit that leaves the generated RTL unchanged would only copy its parent.
A \emph{diagnostic trial} therefore compares the RTL \editHL{files} of $P'$ and its parent under fixed reference
hyperparameters and excludes a matching candidate from further expansion (line~\ref{line:diag}).

\noindent\textbf{Backpropagate.}
In the backpropagate step (line~\ref{line:backprop}), the controller records the result of the generation in the tree.
The new node receives $B(n)=C(P',\theta)$ and $N(n)=1$.
If the build or the inherited trial fails, the node copies its parent's cost and is never selected for expansion.
The controller then updates the best cost and visit count of each node on the path to the root.

When the budget is exhausted, EvolveHLS returns the \emph{final evolved code}, which is the best accepted code, with
its tuned hyperparameters (line~\ref{line:return}).
Each library entry stores this pair.

\begin{figure}[!t]
\centering
\includegraphics[width=0.92\columnwidth]{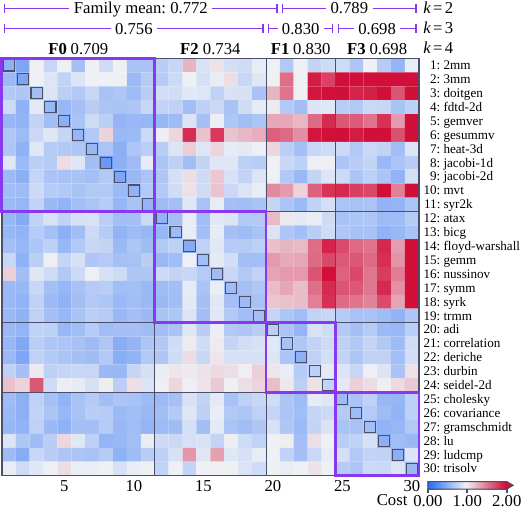}
\par\vspace{-7.5pt}
\caption{Cost of each design (column) under the tuned hyperparameters of each source design (row), both
in the order of the list. Blue is a low cost, white the stock cost of one, and red a cost of two or more. Diagonal boxes mark the design-specific cost. Outlines mark the
four families; the text above gives the family mean cost for two, three, and four
families.}
\label{fig:family-identification}
\end{figure}
\par\vspace{-4pt}
\section{EvolveHLS: Cross-Design Optimization Transfer}
\vspace{-2pt}
\label{sec:transfer}
\noindent
This section describes Part~2 of Figure~\ref{fig:framework}, which transfers the library of
Section~\ref{sec:evolution} to unseen designs.
Part~2.1 (\textcolor{latteGreen}{green}) is a one-time offline step.
It uses the source designs to build the design families, fit the family rule, and select one
representative for each family.
An \emph{unseen design} is C/C++ code that takes no part in this step.
Part~2.2 (\textcolor{latteBlue}{blue}) runs for each unseen design and reuses the results of
Part~2.1.
It needs only one stock run to classify the unseen design into an existing family.
Each of the $N$ designs is the unseen design once, which gives $N$ \emph{folds}.
In each fold, the other $N-1$ designs are the source designs and form the training set.
The clustering, the feature reduction, the family rule, and the representatives use the training
set only.

This methodology needs only tuning runs and one stock run of each design, and no step is
specific to a benchmark suite.

\noindent\textbf{Family identification.}
We first tune the hyperparameters of stock Bambu for each of the $N-1$ source designs with OpenTuner.
We then run each source design with the hyperparameters tuned for each of the other source designs.
\editHL{The resulting costs are the \emph{transfer response} of the design, and a failed run has a cost of one.} A run \textit{fails} when C/RTL co-simulation fails or the generated hardware does not meet the timing requirement. A cost above one is not a failure and stays as measured.
The transfer responses of all source designs form the cost matrix of Figure~\ref{fig:family-identification}.
\editHL{K-means clustering takes this matrix as its input and groups the designs with similar transfer responses.}
The cluster labels are the \emph{reference family assignments}.
The families show which hyperparameters work well on a set of designs.
\editHL{We therefore expect that code evolved for one design also helps the other designs of its family
(Section~\ref{sec:families-results}).}

The number of families $k$ sets how close the families come to design-specific tuning.
The \emph{design-specific hyperparameters}, which are tuned for the design itself, give the lowest cost for
most designs, as the diagonal of Figure~\ref{fig:family-identification} shows.
With one family, all designs share one set of hyperparameters, which gives the highest mean cost.
The \emph{family mean cost} is the mean cost of the designs of a family under the tuned hyperparameters of the other
designs of that family.
A value close to the design-specific cost means that the hyperparameters of one member suit the other members of the
family.
Its average across the $N$ folds falls from 0.905 with one family to 0.766 with four and 0.756 with six.
It decreases with every added family, while every family needs its own evolved code.
We use four families as a trade-off between the mean cost and the number of evolved codes.

Figure~\ref{fig:family-identification} shows the cost matrix for all $N$ designs as a heat map, with
the four families outlined.
In a good set of families, the cells inside the outlines are blue (low cost) and the red cells
(high cost) lie outside, so
hyperparameters transfer well only within a family.

\noindent\textbf{Family rule.}
The families cannot place the unseen design, which is the $N$th design and is not in the training set, since measuring
its transfer response requires many tuning runs.
Using the $N-1$ training designs, we therefore look for design features that reproduce the families and that a single
stock run provides.
\editHL{The 142 candidate features come from four groups, namely the C code (operation counts, loop structure), HLS
(control steps, allocated resources), the generated RTL (controller states), and post-Yosys synthesis (area).}
\editHL{\emph{Feature reduction} selects the few features that the family rule uses.}
\editHL{A deterministic script scores each feature and each pair of features by the leave-one-out accuracy of a
decision tree of depth two that predicts the reference family assignments.}
A tie goes to the candidate with fewer features and then to the lower Gini impurity~\cite{breiman1984cart}.
One such search compares many candidates on few designs, so a single design can change its result.
The script therefore repeats the search with each source design removed in turn and keeps the features that win in
more than half of these searches.
The \emph{family rule} is the decision tree of depth two fitted on the selected features.
The family that the rule assigns to a design is its \emph{predicted family}.
\editHL{Feature reduction selects two features, the presence of floating-point division and the stock synthesized
area.}
The rule therefore has a yes-or-no test on division and a threshold on area, and their four combinations are the four
families.
\editHL{As an example, the rule fitted on all $N$ designs assigns a design without division to family F2 of
Figure~\ref{fig:family-identification} if its area is at most 16{,}900\,\si{\micro\meter\squared} and to F0
otherwise.}
It assigns a design with division to F3 if its area is at most 37{,}800\,\si{\micro\meter\squared} and to F1
otherwise.
Each fold selects its own features and fits its own rule, so a predicted family in Table~\ref{tab:best-cost-results}
can differ from this example.

With the families and the features from the training set of each fold, division is selected in 27 of the 30 folds and area in 22, both together in 21, and no other feature in more than two.
When we build the families once on all $N$ designs and repeat only the feature search with each design
removed, the same two features win most searches (25 of 30 for division, 22 for area).

\noindent\textbf{Representative selection.}
Each family needs one evolved algorithm in the library, which is its \emph{representative}.
\editHL{We choose the design to evolve from the tuning data, so the choice needs no evolved code.}
Within each family, the representative is the design whose tuned hyperparameters give the lowest mean cost on the
other training designs of that family.
This design gives its family the largest benefit from hyperparameter tuning, and we expect its evolved code to
transfer in the same way.
\editHL{EvolveHLS then evolves this design only, which gives one evolution for each family.}

\noindent\textbf{Transfer to an unseen design.}
\editHL{Family-specific EvolveHLS applies the library to an unseen design with one of two methods, and neither needs
tuning, evolution, or LLM tokens.}
\editHL{With the \emph{family rule}, EvolveHLS extracts the selected features of the unseen design from one stock run,
predicts its family, and applies the library entry of that family's representative unchanged.}
\editHL{After the stock run, it needs one run and is the fastest.}
\editHL{With the \emph{best of $k$}, a user applies the representatives of all $k$ families to the unseen design and
keeps the one with the lowest cost.}
\editHL{It needs $k$ runs and no family rule, and its cost is never higher than with the family rule.}
If the \editHL{QoR} is still insufficient, a user can run design-specific EvolveHLS, which evolves code for the unseen
design itself and has the highest optimization effort.
\editHL{Table~\ref{tab:options-summary} compares them.}
\editHL{If the transferred code fails or gives a cost above one, the unseen design falls back to the original code with a cost of one.}
\editHL{We call this the \emph{effective cost}.}

\par\vspace{-4pt}
\section{Experimental Setup}
\vspace{-2pt}
\label{sec:setup}
\label{sec:objective}
\label{sec:trial-evaluation}
\label{sec:framework-evaluation}
\noindent\textbf{Common setup.}
\underline{\textit{Platform and tools.}}
We ran EvolveHLS and the design evaluations on a server with one AMD EPYC 7713 64-core processor.
We used Claude Code as the agent harness and Claude Opus 5 (\texttt{claude-opus-5}) as the LLM.
\editHL{We used stock PandA-Bambu at commit \texttt{380f327c}, with Clang 16.0.4 as its C frontend and Verilator 5.026
for C/RTL co-simulation.}
\editHL{For synthesis and timing analysis, we used Yosys 0.67 and OpenROAD through OpenROAD-flow-scripts with the
Nangate45 typical library.}
\editHL{The supplementary material~\cite{evolvehls2026vda} lists the tool revisions.}

\noindent\underline{\textit{Benchmarks and cost.}}
We use the 30 PolyBench/C benchmarks~\cite{pouchet2016polybench}, which prior HLS studies
use~\cite{agostini2022soda,ye2022scalehls,pouget2025nlpdse}.
\editHL{They span six suite categories, namely data mining, BLAS routines, linear algebra kernels, linear algebra
solvers, medley, and stencils, which are separate from the design families.}
Each design has a C testbench and a fixed timing requirement of 5\,ns.
All experiments use the cost in Equation~\eqref{eq:cost} with $w_{\mathrm{L}}=0.6$ and $w_{\mathrm{A}}=0.4$.
Latency is the simulated cycle count multiplied by the clock period that static timing analysis measures after
synthesis, and area is the synthesized area.
A trial is valid when the compiler build succeeds, C/RTL co-simulation passes, and the generated hardware
meets the timing requirement (Section~\ref{sec:transfer}). 

\noindent\textbf{Design-specific evolution.}
\underline{\textit{Bambu hyperparameters.}}
We tune 27 hyperparameters of stock Bambu.
\editHL{Nine are high-level algorithm choices, such as the scheduler and the module binding algorithm, and eighteen
are lower-level parameters of the four compiler stages or shared across them.}
Initial tuning optimizes the nine high-level choices, with the remaining hyperparameters at their defaults.
\editHL{During evolution, the agent can change one high-level choice per generation, and each proposal can tune the
lower-level hyperparameters of the active stage and the shared hyperparameters.}
The diagnostic trial uses the high-level choices of the best accepted hyperparameters, with the lower-level
hyperparameters at their defaults.
The supplementary material~\cite{evolvehls2026vda} gives the full list.

\noindent\underline{\textit{EvolveHLS budget.}}
Each EvolveHLS run starts with 300 OpenTuner trial requests of initial tuning, with at most 32 concurrent trials.
It then runs $G=100$ generations of code evolution.
Each generation has at most eight proposal trials, and each trial has a timeout of 3,600\,s.
The selection uses an initial exploration weight $\lambda_0=0.1$ and a progressive-widening exponent $\beta=0.5$.
We run EvolveHLS once on each of the 30 benchmarks.

\noindent\underline{\textit{OpenTuner baseline and iso-runtime.}}
\editHL{The OpenTuner baseline optimizes the same 27 hyperparameters on stock Bambu and runs for 3,000 trial requests
per benchmark.}
\editHL{For the iso-runtime comparison, the time at which OpenTuner completes these requests is the cutoff.}
\editHL{We take the lowest-cost accepted result that EvolveHLS reaches by that cutoff.}
\editHL{For \texttt{cholesky}, we recompute OpenTuner's cost with EvolveHLS's stock reference, since the stock
run of the OpenTuner experiment differs. Both stock runs have the same cycle count, but the latency differs by 1.9\% and
the area by 0.2\%, so the flow is not fully repeatable.}

\noindent\textbf{Transfer to unseen designs.}
\underline{\textit{One-time family construction.}}
The OpenTuner runs above give the tuned hyperparameters of each benchmark.
For the transfer responses, we run each benchmark on stock Bambu with the tuned hyperparameters of each of the 30
benchmarks, which gives 900 costs.
A fold uses only the costs among its source designs, and its k-means clustering uses 2,000 random starts.
The folds exist only to test the approach on designs that it has not seen.
We match the four families of a fold one-to-one to the families F0 to F3 of Figure~\ref{fig:family-identification},
which uses all 30 benchmarks, so that the matched families share the most designs.
We evolve every benchmark because design-specific EvolveHLS is our baseline, so the library holds 30 entries.
Each fold takes its representatives from it.

\noindent\underline{\textit{Transfer evaluation.}}
\editHL{The transfer evaluation measures the cost of family-specific EvolveHLS on the 30 unseen designs, one per
fold.}
\editHL{We compare it with design-specific EvolveHLS and with the one-size-fits-all tool, which is stock Bambu with
defaults.}

\editHL{To test whether the families hold for evolved code, we also run each benchmark with each of the 30 library
entries, which gives 900 \emph{transfer costs}.}
\editHL{We compare the transfer costs within and across the families of Figure~\ref{fig:family-identification},
excluding each entry's own benchmark.}

\par\vspace{-4pt}
\section{Results and Analysis}
\vspace{-2pt}
\label{sec:results}
\noindent

\par\vspace{-4pt}
\subsection{Design-Specific EvolveHLS}
\vspace{-2pt}
\noindent
Within 100 generations, design-specific EvolveHLS reduces the mean cost by 45.1\% relative to stock Bambu.
Table~\ref{tab:design-specific-results} compares it with OpenTuner at the iso-runtime cutoff and gives the latency and
area behind each cost in physical units.
Design-specific EvolveHLS has a 10.8\% lower mean cost than OpenTuner and the lower cost on most benchmarks.
Relative to stock Bambu, it reduces latency on all 30 benchmarks and area on 29,
and by more than OpenTuner on average.
This cutoff favors OpenTuner, since it excludes the gaps between OpenTuner sessions and charges EvolveHLS for its
initial tuning, LLM calls, builds, failed attempts, retests, and waits.
This cost reduction is the combined outcome of code evolution and hyperparameter
tuning. Initial tuning with OpenTuner alone gives a mean cost of 0.733.
The 100 generations of code evolution, in which the LLM agent edits the code and proposes the
hyperparameters, lower it to 0.549.
The hyperparameters that the agent proposes account for 62.2\% of this reduction and its accepted
code changes for the rest.
\editHL{We attribute $C(P,\theta)-C(P',\theta)$ of an accepted generation to the code and the
remaining drop to the hyperparameters (example in Section~\ref{sec:discussion}).}
However, cost reductions are not equally hard to obtain.
A reduction from an already tuned design is harder and more meaningful than the first reduction from
stock Bambu, and standalone OpenTuner stops at a higher cost after 3,000 trial requests.
Our GitHub repository~\cite{evolvehls2026vda} gives the full code diff trace of each design.

\begin{table}[!t]
\setlength{\abovecaptionskip}{0pt}
\caption{Iso-runtime results of stock Bambu, OpenTuner (OT), and design-specific EvolveHLS (EH-DS). Cost: stock
Bambu = 1.00; green: lower cost.}
\label{tab:design-specific-results}
\label{tab:raw-latency-area}
\vspace{-2pt}
\centering
\colorlet{tableBest}{black}
\colorlet{tableBestFill}{latteGreen!25!latteBase}
\newcommand{\lowercost}[1]{\cellcolor{tableBestFill}\textcolor{tableBest}{#1}}
\fontsize{9}{10}\selectfont
\setlength{\aboverulesep}{1pt}
\setlength{\belowrulesep}{1pt}
\renewcommand{\arraystretch}{0.90}
\setlength{\tabcolsep}{3pt}
\resizebox{0.850\columnwidth}{!}{%
\begin{tabular}{@{}lcccccccc@{}}
\toprule
& \multicolumn{3}{c}{Latency (\si{\micro\second})} & \multicolumn{3}{c}{Area ($10^3$\,\si{\micro\meter\squared})} & \multicolumn{2}{c}{Cost} \\
\cmidrule(lr){2-4}\cmidrule(lr){5-7}\cmidrule(l){8-9}
Benchmark & Stock & OT & EH-DS & Stock & OT & EH-DS & OT & EH-DS \\
\midrule
\texttt{2mm} & 232 & 141 & 107 & 22.4 & 17.3 & 17.5 & 0.676 & \lowercost{0.591} \\
\texttt{3mm} & 218 & 106 & 65.1 & 28.9 & 16.7 & 14.4 & 0.522 & \lowercost{0.378} \\
\texttt{adi} & 367 & 266 & 265 & 54.7 & 41.5 & 40.4 & 0.739 & \lowercost{0.729} \\
\texttt{atax} & 68.3 & 33.8 & 30.5 & 16.0 & 14.8 & 11.8 & 0.668 & \lowercost{0.563} \\
\texttt{bicg} & 41.6 & 19.3 & 20.2 & 15.9 & 16.3 & 12.8 & 0.688 & \lowercost{0.614} \\
\texttt{cholesky} & 253 & 146 & 132 & 29.5 & 23.7 & 22.8 & 0.669 & \lowercost{0.621} \\
\texttt{correlation} & 240 & 159 & 131 & 47.4 & 35.1 & 28.8 & 0.692 & \lowercost{0.570} \\
\texttt{covariance} & 227 & 119 & 120 & 29.2 & 23.5 & 20.2 & 0.637 & \lowercost{0.593} \\
\texttt{deriche} & 427 & 250 & 186 & 102 & 69.1 & 71.0 & 0.623 & \lowercost{0.540} \\
\texttt{doitgen} & 66.9 & 36.7 & 33.4 & 15.9 & 14.8 & 12.7 & 0.703 & \lowercost{0.620} \\
\texttt{durbin} & 25.8 & 18.6 & 18.0 & 38.9 & 34.6 & 34.6 & 0.787 & \lowercost{0.774} \\
\texttt{fdtd-2d} & 295 & 189 & 121 & 31.9 & 23.1 & 27.9 & 0.674 & \lowercost{0.595} \\
\texttt{floyd-warsh.} & 379 & 155 & 116 & 8.54 & 7.48 & 7.27 & 0.596 & \lowercost{0.524} \\
\texttt{gemm} & 370 & 223 & 199 & 16.5 & 17.6 & 13.1 & 0.788 & \lowercost{0.641} \\
\texttt{gemver} & 107 & 74.6 & 59.6 & 27.0 & 18.4 & 17.1 & 0.692 & \lowercost{0.588} \\
\texttt{gesummv} & 190 & 62.9 & 53.1 & 17.3 & 21.2 & 16.3 & 0.689 & \lowercost{0.546} \\
\texttt{gramschm.} & 139 & 73.5 & 70.4 & 33.5 & 34.2 & 18.3 & 0.727 & \lowercost{0.524} \\
\texttt{heat-3d} & 311 & 100 & 135 & 43.0 & 47.9 & 27.5 & 0.639 & \lowercost{0.516} \\
\texttt{jacobi-1d} & 24.2 & 3.09 & 3.58 & 35.7 & 29.8 & 23.0 & 0.410 & \lowercost{0.347} \\
\texttt{jacobi-2d} & 259 & 45.6 & 69.6 & 29.3 & 29.2 & 17.5 & 0.505 & \lowercost{0.401} \\
\texttt{lu} & 466 & 176 & 206 & 23.3 & 18.7 & 16.5 & \lowercost{0.547} & \lowercost{0.547} \\
\texttt{ludcmp} & 327 & 169 & 166 & 36.7 & 22.7 & 21.2 & 0.558 & \lowercost{0.537} \\
\texttt{mvt} & 34.9 & 7.14 & 11.5 & 17.1 & 16.7 & 16.3 & \lowercost{0.512} & 0.577 \\
\texttt{nussinov} & 263 & 144 & 192 & 16.0 & 14.4 & 14.0 & \lowercost{0.686} & 0.789 \\
\texttt{seidel-2d} & 226 & 164 & 163 & 19.9 & 16.8 & 16.1 & 0.773 & \lowercost{0.757} \\
\texttt{symm} & 141 & 94.6 & 78.3 & 20.6 & 17.6 & 16.0 & 0.742 & \lowercost{0.642} \\
\texttt{syr2k} & 472 & 237 & 206 & 19.4 & 19.3 & 14.4 & 0.698 & \lowercost{0.557} \\
\texttt{syrk} & 187 & 120 & 79.6 & 16.6 & 14.1 & 13.3 & 0.724 & \lowercost{0.575} \\
\texttt{trisolv} & 15.7 & 7.11 & 8.24 & 16.3 & 15.1 & 14.7 & \lowercost{0.641} & 0.674 \\
\texttt{trmm} & 97.9 & 62.3 & 46.9 & 15.1 & 14.7 & 16.0 & 0.772 & \lowercost{0.713} \\
\bottomrule
\end{tabular}%
}
\end{table}
\begin{table}[!t]
\setlength{\abovecaptionskip}{0pt}
\caption{Family-specific (EH-FS) and design-specific (EH-DS) EvolveHLS on each unseen design. Fam.: family
predicted by the rule of the fold of the design; Repr.: representative. Stock Bambu = 1.00. Values above 1.00 are printed
as 1.00; the Mean row uses the measured values.}
\label{tab:best-cost-results}
\label{tab:latency-area-results}
\vspace{-2pt}
\centering
\fontsize{9}{10}\selectfont
\setlength{\aboverulesep}{1pt}
\setlength{\belowrulesep}{1pt}
\renewcommand{\arraystretch}{0.90}
\setlength{\tabcolsep}{3pt}
\resizebox{0.9\columnwidth}{!}{%
\begin{tabular}{@{}lclcccccc@{}}
\toprule
& & & \multicolumn{3}{c}{EH-FS} & \multicolumn{3}{c}{EH-DS} \\
\cmidrule(lr){4-6}\cmidrule(l){7-9}
Benchmark & Fam. & Repr. & Cost & $L/L_0$ & $A/A_0$ & Cost & $L/L_0$ & $A/A_0$ \\
\midrule
\texttt{2mm} & F0 & \texttt{syr2k} & 0.595 & 0.468 & 0.784 & 0.532 & 0.413 & 0.712 \\
\texttt{3mm} & F0 & \texttt{syr2k} & 0.559 & 0.538 & 0.589 & 0.361 & 0.295 & 0.460 \\
\texttt{fdtd-2d} & F0 & \texttt{syr2k} & 0.682 & 0.671 & 0.699 & 0.592 & 0.572 & 0.621 \\
\texttt{gemm} & F0 & \texttt{syr2k} & 0.633 & 0.558 & 0.746 & 0.563 & 0.377 & 0.840 \\
\texttt{gemver} & F0 & \texttt{syr2k} & 0.650 & 0.629 & 0.681 & 0.477 & 0.374 & 0.631 \\
\texttt{heat-3d} & F0 & \texttt{gemver} & 0.546 & 0.436 & 0.710 & 0.493 & 0.409 & 0.620 \\
\texttt{jacobi-1d} & F0 & \texttt{syr2k} & 0.751 & 0.697 & 0.833 & 0.344 & 0.148 & 0.638 \\
\texttt{jacobi-2d} & F0 & \texttt{syr2k} & 0.689 & 0.708 & 0.660 & 0.368 & 0.213 & 0.601 \\
\texttt{nussinov} & F0 & \texttt{syr2k} & 0.965 & 1.00 & 0.843 & 0.694 & 0.492 & 0.997 \\
\texttt{symm} & F0 & \texttt{syr2k} & 0.662 & 0.564 & 0.810 & 0.619 & 0.522 & 0.763 \\
\texttt{adi} & F1 & \texttt{deriche} & 0.924 & 0.994 & 0.818 & 0.709 & 0.709 & 0.709 \\
\texttt{correlation} & F1 & \texttt{adi} & 0.889 & 0.945 & 0.806 & 0.570 & 0.545 & 0.607 \\
\texttt{ludcmp} & F1 & \texttt{adi} & 0.789 & 0.841 & 0.710 & 0.449 & 0.397 & 0.527 \\
\texttt{atax} & F2 & \texttt{syrk} & 0.538 & 0.417 & 0.719 & 0.546 & 0.428 & 0.722 \\
\texttt{bicg} & F2 & \texttt{syrk} & 0.581 & 0.436 & 0.799 & 0.585 & 0.450 & 0.787 \\
\texttt{doitgen} & F2 & \texttt{syrk} & 0.653 & 0.565 & 0.786 & 0.616 & 0.498 & 0.794 \\
\texttt{floyd-warsh.} & F2 & \texttt{bicg} & 1.00 & 1.00 & 0.932 & 0.441 & 0.202 & 0.800 \\
\texttt{gesummv} & F2 & \texttt{bicg} & 0.641 & 0.561 & 0.762 & 0.526 & 0.271 & 0.910 \\
\texttt{mvt} & F2 & \texttt{syrk} & 0.457 & 0.329 & 0.650 & 0.415 & 0.199 & 0.739 \\
\texttt{syr2k} & F2 & \texttt{syrk} & 0.562 & 0.446 & 0.737 & 0.557 & 0.435 & 0.741 \\
\texttt{syrk} & F2 & \texttt{bicg} & 0.666 & 0.558 & 0.828 & 0.552 & 0.423 & 0.745 \\
\texttt{trmm} & F2 & \texttt{bicg} & 0.682 & 0.595 & 0.813 & 0.653 & 0.574 & 0.771 \\
\texttt{cholesky} & F3 & \texttt{gramschm.} & 0.699 & 0.650 & 0.773 & 0.621 & 0.519 & 0.773 \\
\texttt{covariance} & F3 & \texttt{gramschm.} & 0.544 & 0.497 & 0.616 & 0.560 & 0.509 & 0.636 \\
\texttt{deriche} & F3 & \texttt{cholesky} & 0.971 & 1.00 & 0.688 & 0.539 & 0.511 & 0.580 \\
\texttt{durbin} & F3 & \texttt{gramschm.} & 0.798 & 0.801 & 0.793 & 0.760 & 0.697 & 0.854 \\
\texttt{gramschm.} & F3 & \texttt{cholesky} & 0.761 & 0.767 & 0.751 & 0.524 & 0.508 & 0.547 \\
\texttt{lu} & F3 & \texttt{gramschm.} & 0.562 & 0.504 & 0.650 & 0.528 & 0.440 & 0.661 \\
\texttt{seidel-2d} & F3 & \texttt{gramschm.} & 0.826 & 0.944 & 0.647 & 0.741 & 0.713 & 0.783 \\
\texttt{trisolv} & F3 & \texttt{gramschm.} & 0.723 & 0.658 & 0.822 & 0.526 & 0.321 & 0.834 \\
\midrule
Mean &  &  & 0.701 & 0.669 & 0.749 & 0.549 & 0.439 & 0.714 \\
\bottomrule
\end{tabular}%
}
\end{table}
\begin{figure*}[!t]
\centering
\includegraphics[width=\textwidth]{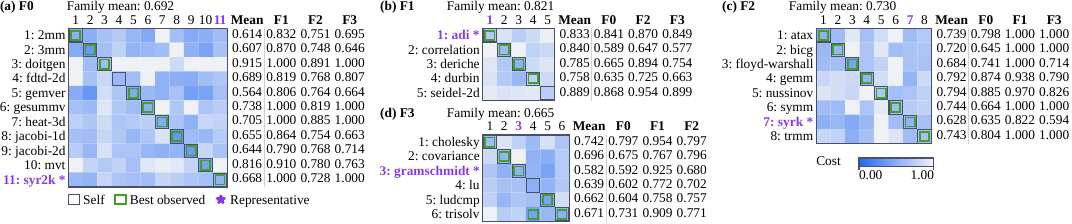}
\par\vspace{-8.5pt}
\caption{Cost of cross-design transfer within each family (rows: source designs; columns:
receiving designs; dark boxes: design-specific results; green boxes: lowest cost across the
library\editHL{, or the design-specific result when it is within 0.05 of that cost}; $*$: most frequently
selected representative).\editHL{ The Mean column includes the design-specific cell.}}
\label{fig:transfer-results}
\vspace{-1mm}
\end{figure*}

\par\vspace{-4pt}
\subsection{Family-Specific EvolveHLS on Unseen Designs}
\label{sec:families-results}
\label{sec:latency-area-results}
\vspace{-2pt}
\noindent\textbf{Transfer to unseen designs.}
Table~\ref{tab:best-cost-results} lists the cost, latency, and area of family-specific EvolveHLS with the
family rule and of design-specific EvolveHLS on each benchmark.
No transfer fails, and only the transfer to \texttt{floyd-warshall} has a cost above stock Bambu.
Table~\ref{tab:options-summary}(a) compares both methods of family-specific EvolveHLS with OpenTuner and
design-specific EvolveHLS on the unseen designs, and it gives the measured values behind Figure~\ref{fig:adaptation}.
With the family rule, family-specific EvolveHLS reduces the mean cost by 29.9\% relative to the
one-size-fits-all tool, with no optimization on the unseen design.
Its mean cost is above that of design-specific EvolveHLS, and latency accounts for most of this difference.
OpenTuner on the unseen design itself reaches a lower mean cost, but it needs 3,000 trial requests.
The family rule keeps 87.7\% of this cost reduction and is about 30$\times$ faster.
The best of four has a lower mean cost than OpenTuner and is about 12$\times$ faster.

\begin{table}[!t]
\setlength{\abovecaptionskip}{0pt}
\caption{(a) OpenTuner and EvolveHLS on an unseen design. (b) Other selections of the library entry in place of the
family rule. Lower cost is better. For family-specific EvolveHLS, \#HLS runs excludes the stock run, and Time
includes it. B: billion; M: million.}
\label{tab:options-summary}
\vspace{-2pt}
\centering
\fontsize{9}{10}\selectfont
\setlength{\tabcolsep}{3pt}
\setlength{\aboverulesep}{1pt}
\setlength{\belowrulesep}{1pt}
\renewcommand{\arraystretch}{0.90}
\resizebox{0.861\columnwidth}{!}{%
\begin{tabular*}{314.44pt}{@{}lr!{\extracolsep{\fill}}cccc@{}}
\toprule
& & & \multicolumn{2}{c}{Family-specific EvolveHLS} & Design-specific \\
\cmidrule(lr){4-5}
\multicolumn{2}{@{}l}{(a) Method} & OpenTuner & Family rule & Best of four & EvolveHLS \\
\midrule
\multicolumn{2}{@{}l}{\textit{One-time}\hskip 6pt plus 1filll\relax Time} & None & 539\,h & 539\,h & None \\
\multicolumn{2}{@{}l}{\textit{offline step}\hskip 6pt plus 1filll\relax Tokens} & None & 3.89\,B & 3.89\,B & None \\
\midrule
\textit{Each} & \#trials & 3,000 & -- & -- & 300 \\
\textit{unseen} & \#generations & -- & -- & -- & 100 \\
\textit{design} & \#HLS runs & 3,000 & 1 & 4 & >1,000 \\
& Time & 11.4\,h & 23.3\,min & 56.0\,min & 39.3\,h \\
& Tokens & None & None & None & 817\,M \\
& Failed & -- & 0.00\% & 0.00\% & -- \\
& Cost & 0.659 & 0.701 & 0.602 & 0.549 \\
\bottomrule
\end{tabular*}%
}

\vspace{4pt}
\resizebox{0.861\columnwidth}{!}{%
\begin{tabular}{@{}lccc@{}}
\toprule
(b) Selection, 1 run each & Random library entry & Random representative & One family \\
\midrule
\makebox[78.98pt][r]{Failed} & 15.1\% & 10.8\% & 16.7\% \\
\makebox[78.98pt][r]{Cost} & 0.817 & 0.799 & 0.697 \\
\bottomrule
\end{tabular}%
}
\end{table}

\begin{figure}[!t]
\centering
\includegraphics[width=0.76\columnwidth]{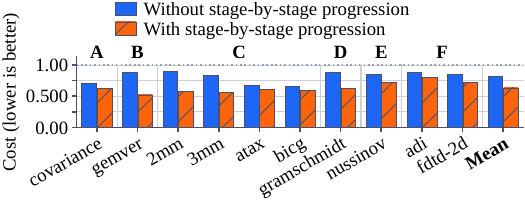}
\par\vspace{-8pt}
\caption{Final cost after 100 generations of evolution with and without staging.}
\label{fig:staging-ablation}
\vspace{-4pt}
\end{figure}
\begin{figure}[!t]
\centering
\includegraphics[width=0.9\columnwidth]{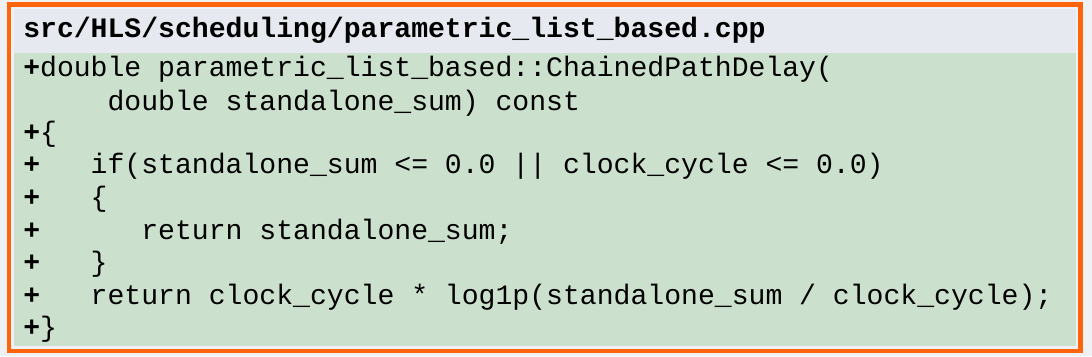}
\par\vspace{-6.5pt}
\caption{Accepted code change of generation 3 of the \texttt{floyd-warshall} run.
New function of the diff against stock Bambu.}
\label{fig:code-diff}
\vspace{-8pt}
\end{figure}
\noindent\textbf{Optimization time and tokens.}
The times and tokens in Table~\ref{tab:options-summary}(a) are averages and include failed attempts and waits.
Of the tokens of design-specific EvolveHLS, 792 million are cached.
The one-time offline cost is an average over the 30 folds, and it is below the time and tokens of the 30
design-specific runs.
The four representative runs take 155\,h of it and all tokens, and the rest is family identification, which
needs no LLM call.
The time of the family rule on each unseen design covers the stock run, transfer, validation, and any
fallback~\cite{evolvehls2026vda}, and it is 101$\times$ faster than design-specific EvolveHLS.

\noindent\textbf{Transferability within design families.}
Figure~\ref{fig:transfer-results} shows the within-family transfer costs in four panels, one for each family of
Figure~\ref{fig:family-identification}.
The Mean column averages the designs of the same family, and each F0 to F3 column averages the designs of that
other family.
Costs are capped at 1.00, since a design with a failed or worse transfer keeps stock Bambu.
Within-family transfers have a mean cost of 0.734, compared with \editHL{0.794} across families,
and a two-sided permutation test gives \editHL{$p={3.00\times10^{-4}}$}.
Evolved code therefore gives a lower cost within its family than across families, as
expected in Section~\ref{sec:transfer}.

\noindent\textbf{Stage profiles of code evolution.}
The \emph{stage profile} of a benchmark gives each of the four stages its share of the cost reduction from the
generations that accepted code with that stage as their active stage.
Table~\ref{tab:stage-profiles} gives the mean profiles by family.
The profile of code evolution differs between the families ($p=0.0234$, permutation test on the family labels), with a
different top stage in each family.
This result supports staging.
The profile of hyperparameter tuning in the same table does not differ between the families
or predict the stage in which evolution helps, as the supplementary
material~\cite{evolvehls2026vda} details.%
\begin{table}[!t]
\setlength{\abovecaptionskip}{0pt}
\caption{Stage profiles by family (FA, MA: function and module allocation; SC: scheduling; BI: binding).}
\label{tab:stage-profiles}
\vspace{-2pt}
\centering
\fontsize{9}{10}\selectfont
\setlength{\tabcolsep}{1.5pt}
\setlength{\aboverulesep}{1pt}
\setlength{\belowrulesep}{1pt}
\renewcommand{\arraystretch}{0.90}
\resizebox{0.8\columnwidth}{!}{%
\begin{tabular}{@{}l*{8}{>{\centering\arraybackslash}p{\dimexpr0.11\columnwidth-3pt\relax}}@{}}
\toprule
& \multicolumn{4}{c}{Tuning (\%)} & \multicolumn{4}{c@{}}{Code evolution (\%)} \\
\cmidrule(lr){2-5}\cmidrule(l){6-9}
Family & FA & MA & SC & BI & FA & MA & SC & BI \\
\midrule
F0 & 5.00 & 63.4 & 9.87 & 21.8 & 50.0 & 21.0 & 15.2 & 13.8 \\
F1 & 9.90 & 57.9 & 16.1 & 16.1 & 20.0 & 18.2 & 11.1 & 50.6 \\
F2 & 0.00 & 47.1 & 33.9 & 18.9 & 1.16 & 26.1 & 56.2 & 16.6 \\
F3 & 0.00 & 51.8 & 24.0 & 24.2 & 27.2 & 47.4 & 10.2 & 15.1 \\
\bottomrule
\end{tabular}%
}
\end{table}

\noindent\textbf{Transfer error and clustering error.}
This analysis locates the cost difference between family-specific and design-specific EvolveHLS.
The \emph{lowest-cost set} is the set of four library entries with the lowest mean effective cost over the 30
designs, found by exhaustive search on the measured costs.
It is a bound and not a tool that a user can apply.
This set is 0.0142 above the cost of design-specific EvolveHLS (the \emph{transfer error})
and 0.137 below that of family-specific EvolveHLS (the \emph{clustering error}), so the choice of the four representatives and the assignment of each unseen design to one of them account for 90.6\% of the difference.

\noindent\textbf{Alternatives to the family rule.}
Table~\ref{tab:options-summary}(b) replaces the family rule with other selections of the library entry in the same 30 folds.
A random library entry and a random representative give a higher mean cost, and part of their transfers
fail.
One family, with one representative selected as in Section~\ref{sec:transfer} from all source designs, reaches
a mean cost close to that of the family rule, but part of its transfers fail.
The best of four outperforms OpenTuner, so the four families and their representatives are sufficient.
An \emph{ideal classification}, which assigns each unseen design to the family whose representative gives it
the lowest cost, would reach this cost with one run.
The family rule is a simple decision tree, and it assigns the unseen design to its reference family in 19 of
the 30 folds.
In most folds, however, another representative gives a lower cost than that of the assigned family.
The family rule therefore has a higher mean cost than the ideal classification, but it needs only one stock run to
classify a design.
A classifier that predicts the lowest-cost representative would reduce the difference.
No transfer fails with the family rule, and neither method needs tuning.

\par\vspace{-4pt}
\section{Discussion}
\label{sec:discussion}
\vspace{-2pt}
\noindent\textbf{Staging ablation.}
We compare design-specific EvolveHLS with and without stage-by-stage progression on ten benchmarks that span all six suite categories of PolyBench, with the same code, inputs, fixed hyperparameters, and 100 generations.
Staging lowers the cost on all ten benchmarks and reduces the mean cost by 22.1\%, as shown in
Figure~\ref{fig:staging-ablation}, where A to F are the suite categories of PolyBench~\cite{pouchet2016polybench}.

\noindent\textbf{Example of an accepted code change.}
\label{sec:code-diff}
Figure~\ref{fig:code-diff} shows a representative accepted code change.
It occurs in generation 3 of the \texttt{floyd-warshall} run, with scheduling as the active stage.
To decide whether chained operations fit in one control step, which takes one clock cycle, stock Bambu adds their estimated
delays. This sum is longer than the delay after synthesis.
The LLM agent identified this weakness and wrote the new function \texttt{ChainedPathDelay}, which replaces
the summed delay $d$ with $T\ln(1+d/T)$, where $T$ is the scheduling budget of one control step. More operations therefore share a control step.
With the same tuned hyperparameters, the evolved code reduces the schedule from 13 to 11 control steps. Latency decreases by 42.2\% and area by 10.4\%, and cost decreases from 0.698 to 0.524 for this code edit.

\par\vspace{-4pt}
\section{Conclusion}
\vspace{-2pt}
\noindent
We presented EvolveHLS, a framework for repository-scale evolution of the allocation, scheduling, and binding
heuristics of an HLS compiler.
Design-specific EvolveHLS reduces the mean cost by 45.1\% relative to stock Bambu.
We also presented a methodology to transfer evolved algorithms across designs, with a one-time offline cost to
build design families from a hyperparameter tuning experiment.
An unseen design is only classified into an existing family, with no tuning, no evolution, and no LLM tokens.
On unseen designs, family-specific EvolveHLS reduces the mean cost by 29.9\% relative to stock Bambu.
Compared with design-specific EvolveHLS, it is 101$\times$ faster per unseen design, at
23.3~minutes against 39.3~hours, after a one-time offline cost of 539\,h, and its mean cost is
27.7\% higher.
With all four representatives and the best one kept, it reaches a lower mean cost than OpenTuner, 0.602
against 0.659, about 12$\times$ faster.

\section*{Acknowledgment}
\noindent
This work was supported in part by the U.S. Department of Energy, Office of Science, Office of Advanced Scientific Computing Research's Advanced Computing Technologies Competitive Portfolios program at Pacific Northwest National Laboratory (PNNL). PNNL is a multi-program national laboratory operated for the U.S. Department of Energy (DOE) by Battelle Memorial Institute under Contract No. DE-AC05-76RL01830. This work was also supported in part by the National Science Foundation (Grant No. 2417658). Any opinions, findings, conclusions, or recommendations are those of the authors and not of the funding institutions.

\balance
\bibliography{bib/bibfile}

\end{document}